\documentclass[conference]{IEEEtran}
\IEEEoverridecommandlockouts

\usepackage{amsmath,amssymb,amsfonts}
\usepackage{bm}
\usepackage{graphicx}
\usepackage{booktabs}
\usepackage{multirow}
\usepackage{array}
\usepackage[ruled,vlined,noend]{algorithm2e}
\usepackage{cite}
\usepackage{xcolor}
\usepackage{url}
\usepackage{balance}
\usepackage{physics}

\newcommand{\defeq}{\triangleq}
\newcommand{\E}{\mathbb{E}}
\newcommand{\diag}{\operatorname{diag}}

\newcommand{\ISTFT}{\operatorname{ISTFT}}
\newcommand{\SIR}{\operatorname{SIR}}
\newcommand{\SDR}{\operatorname{SDR}}
\newcommand{\SAR}{\operatorname{SAR}}
\newcommand{\MSSG}{\operatorname{MSSG}}
\newcommand{\herm}{\mathrm{H}}
\newcommand{\pinv}{\#}
\newcommand{\ii}{\mathrm{j}}
\newcommand{\scorecorr}{\bm{\mathfrak{R}}}

\renewcommand{\arraystretch}{1.08}

\begin{document}

\title{Adaptive Whitening for Online Independent Vector Analysis in Blind Speech Separation Scenarios}

\author{%
\IEEEauthorblockN{Idriss Merah \& Ahmed-Zakaria Ghecham}
\IEEEauthorblockA{Electrical Engineering Department/LDCCP, Ecole Nationale Polytechnique, Algiers, Algeria\\
Email: \{idriss.merah, ahmed$_-$zakaria.ghecham\}@g.enp.edu.dz}
}

\AddToHookNext{shipout/foreground}{%
  \put(0,-32){\makebox[\paperwidth][c]{\normalfont\fontsize{9}{11}\selectfont\color{red}%
    This manuscript is a preprint. Its content may be revised prior to publication.}}%
}
\maketitle

\begin{abstract}
This paper addresses online blind speech separation. It proposes an efficient combining of adaptive whitening with nonholonomic natural-gradient independent vector analysis (NG-IVA). Recursive mean and covariance estimates are used to extract and whiten the dominant $L$-dimensional source subspace before applying the square NG-IVA update. The resulting framework exploits the full microphone array using the conventional IVA structure. Experiments on simulated reverberant mixtures show improved interference rejection and artifact suppression, with particularly large gains in the three-speaker configuration. The additional performance comes at increased computational cost, mainly due to repeated framewise eigendecompositions.
\end{abstract}


\section{Introduction}
\label{sec:introduction}

Speech recorded in a reverberant environment is observed as a convolutive mixture of the active speakers, which makes blind source separation (BSS) particularly challenging. Frequency-domain approaches alleviate this difficulty by transforming the convolutive model into an approximately instantaneous mixture at each short-time Fourier transform (STFT) frequency bin. However, processing the bins independently introduces the well-known permutation ambiguity, since the order of the separated sources may differ from one frequency to another. Independent vector analysis (IVA) addresses this issue by grouping the frequency components associated with each source into a vector and exploiting their statistical dependence across frequency \cite{kim2006,kim2007}.

For online applications, natural-gradient IVA updates the demixing filters as new STFT frames become available and is therefore well suited to sequential speech separation \cite{kim2010}. Conventional square formulations generally assume a determined system, where the number of microphones $M$ equals the number of sources $L$. In practical microphone-array configurations, however, additional sensors are often available, leading to an overdetermined setting with $M>L$. This work exploits this additional spatial information through a recursive adaptive-whitening stage that estimates the dominant $L$-dimensional source subspace before applying square nonholonomic NG-IVA. The nonholonomic update is retained to improve the stability of the adaptation when source activity becomes weak \cite{amari2000}. The paper develops the corresponding online formulation, including the IVA contrast, source score, recursive covariance estimation, adaptive whitening, and instantaneous natural-gradient update. The proposed full-array processing chain is evaluated on representative reverberant mixtures containing two and three speakers and compared with a conventional NG-IVA baseline using only $L$ microphone channels.

The remainder of the paper introduces the signal model and IVA criterion in Section~\ref{sec:model}, derives the adaptive online algorithm in Section~\ref{sec:method}, describes the experiments in Section~\ref{sec:experiments}, and discusses the results in Section~\ref{sec:results}.

\subsection*{Notation}

Scalars are denoted by italic letters, vectors by bold lower-case letters, and matrices by bold upper-case letters. Time-domain indices appear in square brackets, whereas frequency-bin and time-frame indices appear in parentheses. $(\cdot)^T$, $(\cdot)^\herm$, and $(\cdot)^\pinv$ denote transpose, Hermitian transpose, and the pseudoinverse, respectively. The $K{\times K}$ identity matrix is $\mathbf I_K$.

\section{Signal Model and IVA Criterion}
\label{sec:model}

This section moves from the acoustic convolution to its frequency-domain representation, then introduces the permutation ambiguity and the IVA independence criterion used to derive the online update.

\subsection{Convolutive speech mixture}
Let $M$ microphones observe $L$ speech sources, with $M\geq L$. The signal recorded by microphone $m$ is
\begin{equation}
x_m[t]=\sum_{\ell=1}^{L}\sum_{p=0}^{P-1}
a_{m\ell}[p]s_\ell[t-p]+v_m[t],
\label{eq:scalar_convolution}
\end{equation}
where $a_{m\ell}[p]$ is the room impulse response (RIR) from source $\ell$ to microphone $m$, $P$ is its effective length, and $v_m[t] \sim \mathcal{N}(0,\sigma^2)$ denotes an additive Gaussian noise. With
\begin{align*}
\mathbf x[t]&=(x_1[t],\ldots,x_M[t])^T\in\mathbb R^M,\\
\mathbf s[t]&=(s_1[t],\ldots,s_L[t])^T\in\mathbb R^L,\\
\mathbf v[t]&=(v_1[t],\ldots,v_M[t])^T\in\mathbb R^M,
\end{align*}
In vector form, the multichannel model is
\begin{equation}
\mathbf x[t]=\sum_{p=0}^{P-1}\mathbf A[p]\mathbf s[t-p]
+\mathbf v[t],
\label{eq:vector_convolution}
\end{equation}
where $\mathbf A[p]\in\mathbb R^{M\times L}$ whose entries are $a_{m\ell}$ is the impulse response matrix. 

After receiving a frame of length $T$ of the mixture signal, we proceed to compute the STFT in
the current frame,
for an analysis window $\gamma[t]$, hop size $R$, and $F$ frequency bins, the STFT observation at frame $n$ is
\begin{equation}
\mathbf x_{\mathrm{TF}}(f,n)=\text{STFT}(\vb{x}[t])
=\sum_{t=0}^{T-1}\gamma[t]\mathbf x[t-nR]
e^{-\ii 2\pi ft/F}.
\label{eq:stft}
\end{equation}
thus, the convolutive model becomes an instantaneous one at each frequency bin $f$
\begin{equation}
\mathbf x_{\mathrm{TF}}(f,n)
\simeq
\mathbf A_{\text{TF}}(f,n)\mathbf s_{\mathrm{TF}}(f,n)
+\mathbf v_{\mathrm{TF}}(f,n),
\label{eq:narrowband}
\end{equation}
where $\mathbf x_{\mathrm{TF}}(f,n)\in\mathbb C^M$, $\mathbf s_{\mathrm{TF}}(f,n)\in\mathbb C^L$, and $\mathbf A_{\text{TF}}(f,n)\in\mathbb C^{M\times L}$ are the model's time-frequency representation.

\subsection{Frequency permutation ambiguity}
\begin{figure}[t]
\centering
\includegraphics[width=0.76\columnwidth]{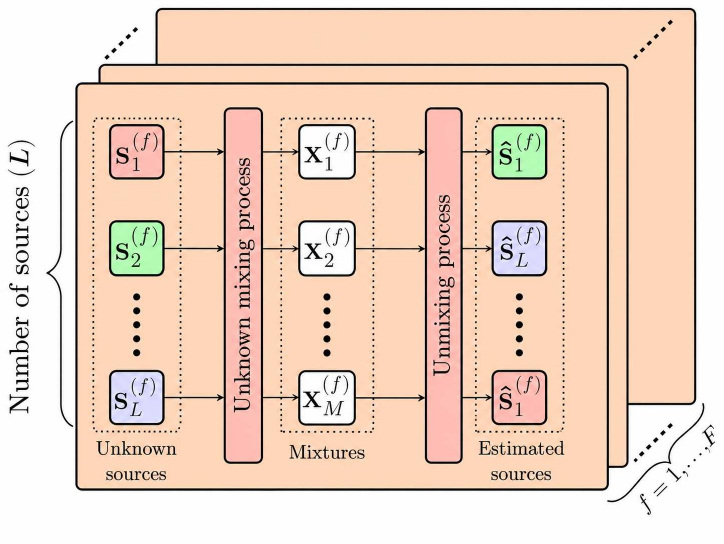}
\caption{Permutation ambiguity in frequency-domain BSS. The estimated output order may differ across frequency bins, preventing coherent broadband reconstruction.}
\label{fig:permutation}
\end{figure}

For a stationary acoustic mixture, $\mathbf A(f)$ does not vary with the frame index $n$. Accordingly, the batch IVA formulation uses a frame-independent demixing matrix $\mathbf W(f)$. In the determined case $M=L$,
\begin{equation}
\mathbf y_{\mathrm{TF}}(f,n)
=
\mathbf W(f)\mathbf x_{\mathrm{TF}}(f,n)
=
\widehat{\mathbf s}_{\mathrm{TF}}(f,n),
\label{eq:frequency_separation}
\end{equation}
where $\mathbf W(f)\in\mathbb C^{L\times L}$. Since source independence is invariant to permutation, different frequency bins may converge to different output orderings, as illustrated in Fig.~\ref{fig:permutation}.
IVA mitigates this ambiguity by grouping the frequency components associated with each output into the broadband vector
\begin{equation}
\mathbf y_{\ell}(n)
=
\left[
y_{\mathrm{TF},\ell}(1,n),\ldots,
y_{\mathrm{TF},\ell}(F,n)
\right]^T
\in\mathbb C^F.
\label{eq:iva_vector}
\end{equation}
The vectors $\{\mathbf y_\ell(n)\}_{\ell=1}^{L}$ are assumed mutually independent, while dependence among the frequency components of each vector is preserved. This dependence promotes a consistent source ordering across frequency bins.

\subsection{IVA criterion and natural gradient}

IVA minimizes the statistical dependence between the source vectors through the Kullback--Leibler divergence
\begin{equation}
\mathcal D_{\mathrm{IVA}}
=
D_{\mathrm{KL}}\!\left(
p(\mathbf y_1,\ldots,\mathbf y_L)
\bigg\|
\prod_{\ell=1}^{L}p_\ell(\mathbf y_\ell)
\right),
\label{eq:iva_kld}
\end{equation}

where
\begin{equation}
D_{\mathrm{KL}}(p\|q)
=
\int p(\mathbf z)
\log\!\left(
\frac{p(\mathbf z)}{q(\mathbf z)}
\right)\mathrm d\mathbf z.
\end{equation}

Using the change of variables induced by \eqref{eq:frequency_separation}, the corresponding negative log-likelihood, up to constants independent of the demixing matrices, is
\begin{equation}
\mathcal J_{\mathrm{IVA}}
=
-\sum_{\ell=1}^{L}
\E\!\left[\log p_\ell(\mathbf y_\ell)\right]
-\sum_{f=1}^{F}
\log\left|\det\mathbf W(f)\right|^2 .
\label{eq:iva_nll}
\end{equation}

The source score function appears directly when differentiating the first term of \eqref{eq:iva_nll}. Assuming a spherically symmetric Laplacian density,
\begin{equation}
p_\ell(\mathbf y_\ell(n))
\propto
\exp\{-||\vb{y}_{\ell}(n)||_2\},
\label{eq:laplacian_prior}
\end{equation}
where $||\vb{y}_{\ell}(n)||_2 {=}\sqrt{
\sum_{\nu=1}^{F}
|y_{\mathrm{TF},\ell}(\nu,n)|^2}$, the complex valuated score function of the output vectors is
\begin{equation}
\varphi_\ell^{(f)}(n)
\defeq
-2
\frac{\partial\log p_\ell(\mathbf y_\ell(n))}
{\partial y_{\mathrm{TF},\ell}^{*}(f,n)}
=
\frac{y_{\mathrm{TF},\ell}(f,n)}
{||\vb{y}_{\ell}(n)||_2}.
\label{eq:score_scalar}
\end{equation}

Define the batch score--output correlation matrix
\begin{equation}
\mathbf R_{\varphi y}(f)
=
\E\!\left[
\boldsymbol\varphi^{(f)}
\mathbf y_{\mathrm{TF}}^{\herm}(f)
\right].
\label{eq:score_correlation_batch}
\end{equation}
Where $
\boldsymbol\varphi^{(f)}(n)
=
(\varphi_1^{(f)}(n),\ldots,
\varphi_L^{(f)}(n))^T $.
The gradient of \eqref{eq:iva_nll} with respect to $\mathbf W(f)$ is then \cite{kim2006}
\begin{equation}
\nabla_{\mathbf W(f)}
\mathcal J_{\mathrm{IVA}}
=
\left[
\mathbf R_{\varphi y}(f)-\mathbf I_L
\right] (\vb{W}^{\herm}(f))^{-1}.
\label{eq:iva_gradient}
\end{equation}

The natural gradient is obtained by multiplying the conventional gradient by the metric term $\mathbf W^{\herm}(f)\mathbf W(f)$,
\begin{align}
\widetilde{\nabla}_{\mathbf W(f)}
\mathcal J_{\mathrm{IVA}}
&=
\nabla_{\mathbf W(f)}
\mathcal J_{\mathrm{IVA}}\,
\mathbf W^{\herm}(f)\mathbf W(f)
\nonumber\\
&=
\left[
\mathbf R_{\varphi y}(f)-\mathbf I_L
\right]\mathbf W(f).
\label{eq:iva_natural_gradient}
\end{align}

Hence, the natural-gradient descent direction is
\begin{equation}
\Delta\mathbf W(f)
=
-\widetilde{\nabla}_{\mathbf W(f)}
\mathcal J_{\mathrm{IVA}}
=
\left[
\mathbf I_L-\mathbf R_{\varphi y}(f)
\right]\mathbf W(f).
\label{eq:batch_ng_direction}
\end{equation}

\section{Adaptive-Whitening Online NG-IVA}
\label{sec:method}

The previous derivation assumes stationary statistics and batch expectations. In the online case, the demixing matrix becomes $\mathbf W(f,n)$ and the expectations are replaced by recursive or instantaneous estimates. Adaptive whitening first projects the $M$ microphone signals onto the $L$-dimensional source subspace before applying NG-IVA.

\subsection{Recursive covariance estimation}

In batch processing, the time-averaged mean and covariance at frequency $f$ are
\begin{align}
    \boldsymbol{\mu}(f)&=\mathbb{E}[\mathbf x_{\mathrm{TF}}(f,n)]& \\
\vb{R}_{\vb{xx}}(f)&{=}\E[\widetilde{\mathbf x}_{\mathrm{TF}}(f,n)
\widetilde{\mathbf x}_{\mathrm{TF}}^{\herm}(f,n)] &
\end{align}

Online, we use instead one-sample estimates and update them recursively with an exponential window. The recursion for the mean vector is
\begin{equation}
\boldsymbol\mu(f,n)
=
\alpha\boldsymbol\mu(f,n-1)
+(1-\alpha)\mathbf x_{\mathrm{TF}}(f,n),
\quad
\label{eq:mean_recursion}
\end{equation}
where $0<\alpha<1$. Then we center the observation as
\begin{equation}
\widetilde{\mathbf x}_{\mathrm{TF}}(f,n)
=
\mathbf x_{\mathrm{TF}}(f,n)
-\boldsymbol\mu(f,n).
\label{eq:centered_observation}
\end{equation}
Using the instantaneous covariance sample
$\widehat{\mathbf R}_{\vb{xx}}^{\mathrm{inst}}(f,n)
=
\widetilde{\mathbf x}_{\mathrm{TF}}(f,n)
\widetilde{\mathbf x}_{\mathrm{TF}}^{\herm}(f,n)$,
the covariance recursive estimate is
\begin{equation}
\mathbf R_{\vb{xx}}(f,n)
=
\alpha\mathbf R_{\vb{xx}}(f,n-1)
+(1-\alpha)
\widehat{\mathbf R}_{\vb{xx}}^{\mathrm{inst}}(f,n),
\label{eq:covariance_recursion}
\end{equation}
where $\mathbf R_{\vb{xx}}(f,n)\in\mathbb C^{M\times M}$ is the adaptive covariance matrix updated at each new frame $n$ across $F$ frequency bins
\subsection{Rank-$L$ adaptive whitening}

Conventional square IVA assumes $M=L$. For $M>L$, the additional microphone diversity information is exploited by projecting the $M$-dimensional observation onto its dominant $L$-dimensional source subspace before applying square IVA.

Consider the eigendecomposition
\begin{equation}
\mathbf R_{\vb{xx}}(f,n)
=
\mathbf E(f,n)\mathbf D(f,n)\mathbf E^{\herm}(f,n),
\label{eq:evd_full}
\end{equation}
with
\begin{equation}
\mathbf E(f,n)
=
\begin{bmatrix}
\mathbf E_L(f,n) & \mathbf E_L^{\perp}(f,n)
\end{bmatrix},
\end{equation}
and, assuming spatially white noise,
\begin{equation}
\mathbf D(f,n)
=
\begin{bmatrix}
\mathbf D_L(f,n) & \mathbf 0\\
\mathbf 0 & \sigma^2\mathbf I_{M-L}
\end{bmatrix}.
\label{eq:eigenvalue_partition}
\end{equation}

Here, $\mathbf E_L(f,n)\in\mathbb C^{M\times L}$ contains the eigenvectors associated with the $L$ dominant eigenvalues in $\mathbf D_L(f,n)$ and spans the estimated source subspace, while $\mathbf E_L^{\perp}(f,n)$ spans its orthogonal complement. The whitening matrix is
\begin{equation}
\mathbf Q(f,n)
=
\mathbf D_L^{-1/2}(f,n)
\mathbf E_L^{\herm}(f,n)
\in\mathbb C^{L\times M}.
\label{eq:whitening_matrix}
\end{equation}

The centered observation is then projected as
\begin{equation}
\underline{\mathbf x}_{\mathrm{TF}}(f,n)
=
\mathbf Q(f,n)
\widetilde{\mathbf x}_{\mathrm{TF}}(f,n)
\in\mathbb C^L.
\label{eq:whitened_observation}
\end{equation}

This preserves the dominant information from the full array while reducing the observation to the $L$ dimensions required by square NG-IVA. The whitened covariance therefore satisfies
\begin{equation}
\mathbf Q(f,n)\mathbf R_{\vb{xx}}(f,n)
\mathbf Q^{\herm}(f,n)
\simeq
\mathbf I_L.
\label{eq:whitening_property}
\end{equation}
\subsection{Instantaneous natural-gradient update}

The whitened observation is separated using the current demixing matrix,
\begin{equation}
\mathbf y_{\mathrm{TF}}(f,n)
=
\mathbf W(f,n)
\underline{\mathbf x}_{\mathrm{TF}}(f,n).
\label{eq:preliminary_output}
\end{equation}

The outputs over all frequencies determine $||\vb{y}_{\ell}(n)||_2$ and therefore the score vector $\boldsymbol\varphi^{(f)}(n)$ in \eqref{eq:score_scalar}. In the online implementation, the batch expectation in \eqref{eq:score_correlation_batch} is replaced by the current one-sample estimate
\begin{equation}
\scorecorr(f,n)
=
\boldsymbol\varphi^{(f)}(n)
\mathbf y_{\mathrm{TF}}^{\herm}(f,n).
\label{eq:instantaneous_score_correlation}
\end{equation}

Thus, the instantaneous counterpart of \eqref{eq:batch_ng_direction} would be
$
[\mathbf I_L-\scorecorr(f,n)]\mathbf W(f,n)
$.
Using the nonholonomic constraint \cite{amari2000}, the diagonal adaptation is suppressed by defining
\begin{align}
\boldsymbol\Lambda(f,n)
&=
\diag\!\left(\scorecorr(f,n)\right),
\label{eq:lambda}\\
\Delta\mathbf W(f,n)
&=
\left[
\boldsymbol\Lambda(f,n)
-
\scorecorr(f,n)
\right]
\mathbf W(f,n).
\label{eq:nonholonomic_gradient}
\end{align}
To normalize the update against input-energy variations, the smoothed whitened power is
\begin{align}
\xi(f,n)
&=
\beta\xi(f,n-1)
+
(1-\beta)
\frac{\|
\underline{\mathbf x}_{\mathrm{TF}}(f,n)
\|_2^2}{L},
\label{eq:power_recursion}
\end{align}
and then $ \displaystyle \eta(f,n)
=
\frac{\eta_0(n)}
{\sqrt{\xi(f,n)+\epsilon}}
$ is the normalized adaptive learning rate and $\eta_0(n)$ is the initial learning rate ($\epsilon>0$) and $0<\beta<1$. The demixing matrix is updated as
\begin{equation}
\mathbf W(f,n+1)
=
\mathbf W(f,n)
+\eta(f,n)\Delta\mathbf W(f,n).
\end{equation}

\subsection{Scaling and reconstruction}

The separated sources remain subject to the inherent BSS scaling ambiguity. Their amplitudes are therefore adjusted using the minimal distortion principle (MDP) \cite{matsuoka2002}. Since the IVA update operates in the reduced $L$-dimensional space, the overall demixing filter in the original microphone space is

\begin{equation}
\mathbf W'(f,n)
=
\mathbf W(f,n)\mathbf Q(f,n)
\in\mathbb C^{L\times M}.
\label{eq:composite_demixing}
\end{equation}

The MDP-scaled filter is

\begin{equation}
\mathbf W_s(f,n)
=
\diag\!\left(
\mathbf W'(f,n)^{\pinv}
\right)
\mathbf W'(f,n),
\label{eq:mdp_scaling}
\end{equation}

and the corresponding scaled outputs are

\begin{equation}
\mathbf y_{\mathrm{TF},s}(f,n)
=
\mathbf W_s(f,n)
\widetilde{\mathbf x}_{\mathrm{TF}}(f,n).
\label{eq:scaled_output}
\end{equation}

The time-domain estimates are finally reconstructed through the inverse STFT,

\begin{equation}
\widehat{s}_{\ell}[t]
=
\ISTFT\!\left(
\{y_{\mathrm{TF},s,\ell}(f,n)\}_{f,n}
\right).
\label{eq:istft_reconstruction}
\end{equation}

\begin{algorithm}[t]
\footnotesize
\caption{Adaptive-whitening online NG-IVA}
\label{alg:adaptive_ngiva}

\KwIn{$M$ microphone signals, source count $L$, STFT parameters, $\alpha$, $\beta$, $\eta_0(n)$, and $\epsilon$}
\KwOut{$L$ estimates $\{\widehat{s}_\ell[t]\}_{\ell=1}^{L}$}

Initialize $\boldsymbol\mu(f,0)=\mathbf0$,
$\mathbf R_{\vb{xx}}(f,0)=\mathbf I_M$,
$\mathbf W(f,0)=\mathbf I_L$, and $\xi(f,0)>0$\;

\ForEach{time frame $n$}{
Compute $\mathbf x_{\mathrm{TF}}(f,n)$ for all $f$\;

\ForEach{frequency bin $f$}{
Update $\boldsymbol\mu(f,n)$ and $\mathbf R_{\vb{xx}}(f,n)$\;
Compute the $L$ dominant eigenpairs, $\mathbf Q(f,n)$, and
$\underline{\mathbf x}_{\mathrm{TF}}(f,n)$\;
Compute $\mathbf y_{\mathrm{TF}}(f,n)$ using $\mathbf W(f,n)$\;
}

Compute $||\vb{y}_{\ell}(n)||_2$ for all $\ell$ from the outputs over frequency\;

\ForEach{frequency bin $f$}{
Compute $\boldsymbol\varphi^{(f)}(n)$ and $\scorecorr(f,n)$\;
Compute $\Delta\mathbf W(f,n)$ and $\eta(f,n)$, then update $\mathbf W(f,n+1)$\;
Apply the MDP scaling and form $\mathbf y_{\mathrm{TF},s}(f,n)$\;
}
}

Apply the inverse STFT to every separated source\;

\end{algorithm}
\subsection{Computational considerations}

For each frame, the main additional operation is the eigendecomposition of an $M{\times}M$ covariance matrix at every frequency bin, with direct complexity $\mathcal O(FM^3)$. The square NG-IVA update is of order $\mathcal O(FL^2)$. The implementation is therefore online in the causal, framewise sense, but not necessarily real-time. Subspace tracking, less frequent whitening updates, or rank-one eigenspace updates could reduce the computational burden.

\section{Experimental Protocol}
\label{sec:experiments}

The evaluation uses clean recorded speech signals mixed in a simulated acoustic environment with additive noise, allowing objective and time-resolved performance assessment.

\subsection{Simulated reverberant mixtures}

RIRs are generated with Pyroomacoustics \cite{scheibler2018} for a $5.5\times3.5\times2.75~\mathrm{m}^3$ room with $RT_{60}=150$ ms. The array contains one central microphone and six surrounding sensors. The 27-s speech signals, sampled at $16$ kHz, are convolved with the RIRs. The STFT uses a 256-point FFT, a Hann window, a 64-sample hop, and $75\%$ overlap, with $\alpha=0.985$ and $\beta=0.5$.

\begin{figure}[t]
\centering
\includegraphics[width=0.39\textwidth]{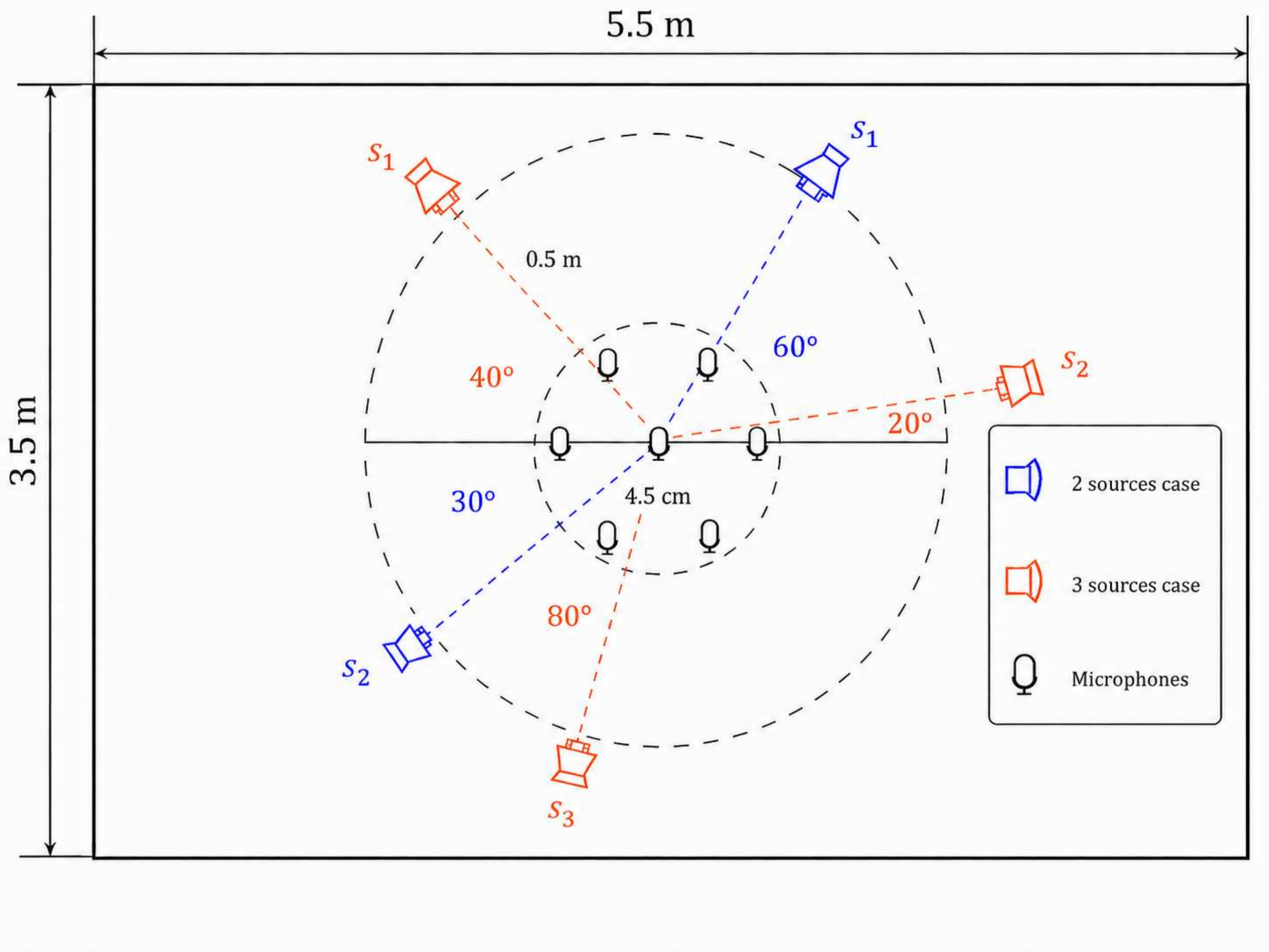}
\caption{Simulated room, seven-microphone array, and source placements for the retained two- and three-speaker configurations. The two-source and three-source placements are represented in blue and orange, respectively.}
\label{fig:simulation_geometry}
\end{figure}

Two representative source configurations are retained for the simulated evaluation: one female and one male speaker (1F+1M), and two female speakers with one male speaker (2F+1M). Their source placements relative to the seven-microphone array are illustrated in Fig.~\ref{fig:simulation_geometry}. The proposed method uses all seven microphone channels. To run the conventional square NG-IVA baseline, only $L$ approximately symmetric microphone channels are retained. The nominal learning rate is halved after each quarter of the recording. Table~\ref{tab:simulation_parameters} summarizes the main settings and Algorithm~\ref{alg:adaptive_ngiva} summarizes the separation steps.

\begin{table}[t]
\centering
\caption{Principal simulation parameters.}
\label{tab:simulation_parameters}
\footnotesize

\begin{tabular}{@{}p{0.31\columnwidth}p{0.63\columnwidth}@{}}
\toprule
Parameter & Value \\
\midrule

Room / reverberation
&
$5.5\times3.5\times2.75~\mathrm{m}^3$,
$RT_{60}=150$ ms
\\

Array
&
Seven microphones: one center and six surrounding sensors
\\

Sampling/durations/noise
&
$16$ kHz / $27$ s/ $\mathbb{E}[|x|^2]/\sigma^2= 5\text{dB}$ 
\\

STFT/frame duration
&
256-point FFT, scaled Hann window, 64-sample hop/ 16 ms
\\

Forgetting factors
&
$\alpha=0.985$, $\beta=0.5$
\\

Two-source $\eta_0$
&
Proposed: $3,1.5,0.75,0.375$;
baseline: $2.5,1.25,0.625,0.3125$
\\

Three-source $\eta_0$
&
Proposed: $2.5,1.25,0.625,0.3125$;
baseline: $2,1,0.5,0.25$
\\

Initialization
&
$\mathbf W(f,0)=\mathbf I_L$,
$\mathbf R_{\vb{xx}}(f,0)=\mathbf I_M$,
$\boldsymbol\mu(f,0)=\mathbf0$
\\

\bottomrule
\end{tabular}
\end{table}

%
%
%

\subsection{Performance measures and component projections}
For each simulated estimate, let $\widehat{\mathbf s}_\ell\in\mathbb R^{T_s}$ denote the finite-length time-domain vector associated with source $\ell$, and let
$\mathbf S=[\mathbf s_1,\ldots,\mathbf s_L]\in\mathbb R^{T_s\times L}$
collect the reference sources. Define the following projectors
\begin{align}
\mathbf P_\ell
&=
\mathbf s_\ell
(\mathbf s_\ell^T\mathbf s_\ell)^{-1}
\mathbf s_\ell^T,
\label{eq:target_projector}\\
\mathbf P_{\mathcal S}
&=
\mathbf S
(\mathbf S^T\mathbf S)^\pinv
\mathbf S^T.
\label{eq:source_subspace_projector}
\end{align}
The target, interference, and artifact components are then computed as
\begin{align}
\mathbf s_{\mathrm{target},\ell}
&=
\mathbf P_\ell
\widehat{\mathbf s}_\ell,
\label{eq:target_component}\\
\mathbf e_{\mathrm{interf},\ell}
&=
(\mathbf P_{\mathcal S}-\mathbf P_\ell)
\widehat{\mathbf s}_\ell,
\label{eq:interference_component}\\
\mathbf e_{\mathrm{artif},\ell}
&=
(\mathbf I_{T_s}-\mathbf P_{\mathcal S})
\widehat{\mathbf s}_\ell.
\label{eq:artifact_component}
\end{align}
Hence,
\begin{equation}
\widehat{\mathbf s}_\ell
=
\mathbf s_{\mathrm{target},\ell}
+\mathbf e_{\mathrm{interf},\ell}
+\mathbf e_{\mathrm{artif},\ell}.
\label{eq:bss_eval_decomposition}
\end{equation}
For mutually orthogonal source vectors, \eqref{eq:target_component}--\eqref{eq:interference_component} reduce to scalar inner-product projections onto the desired source and the remaining sources. In the full BSS-Eval formulation, the projector subspaces may additionally contain the allowed filtered versions of the references.

The performance metrics are the signal-to-distorion-ratio (SDR), the signal-to-interference-ratio (SIR) and the signal-to-artificat-ratio (SAR)
\begin{align}
\SDR_\ell[t]
&=
10\log_{10}
\frac{\|\mathbf s_{\mathrm{target},\ell}[t]\|_2^2}
{\|\mathbf e_{\mathrm{interf},\ell}[t]
+\mathbf e_{\mathrm{artif},\ell}[t]\|_2^2},
\label{eq:sdr}\\
\SIR_\ell[t]
&=
10\log_{10}
\frac{\|\mathbf s_{\mathrm{target},\ell}[t]\|_2^2}
{\|\mathbf e_{\mathrm{interf},\ell}[t]\|_2^2},
\label{eq:sir}\\
\SAR_\ell[t]
&=
10\log_{10}
\frac{\|\mathbf s_{\mathrm{target},\ell}[t]\|_2^2}
{\|\mathbf e_{\mathrm{artif},\ell}[t]\|_2^2}.
\label{eq:sar}
\end{align}

They are evaluated at one-second intervals to expose the transient adaptation and are averaged after convergence. The gradient diagnostic is performed using the mean squared sum of gradients (MSSG)
\begin{equation}
\MSSG(n)
=
\frac{1}{NFL}
\sum_{f=1}^{F}
\sum_{i=1}^{L}
\sum_{j=1}^{L}
|\Delta w_{ij}(f,n)|^2.
\label{eq:mssg}
\end{equation}

\section{Results and Discussion}
\label{sec:results}

The simulated results are examined for the retained 1F+1M and 2F+1M configurations through converged averages and instantaneous trajectories. Gradient convergence is then discussed before turning to the real-array recordings and computational cost.

\subsection{Simulated separation performance}

\begin{figure*}[!t]
\centering
\includegraphics[width=1.05\textwidth]{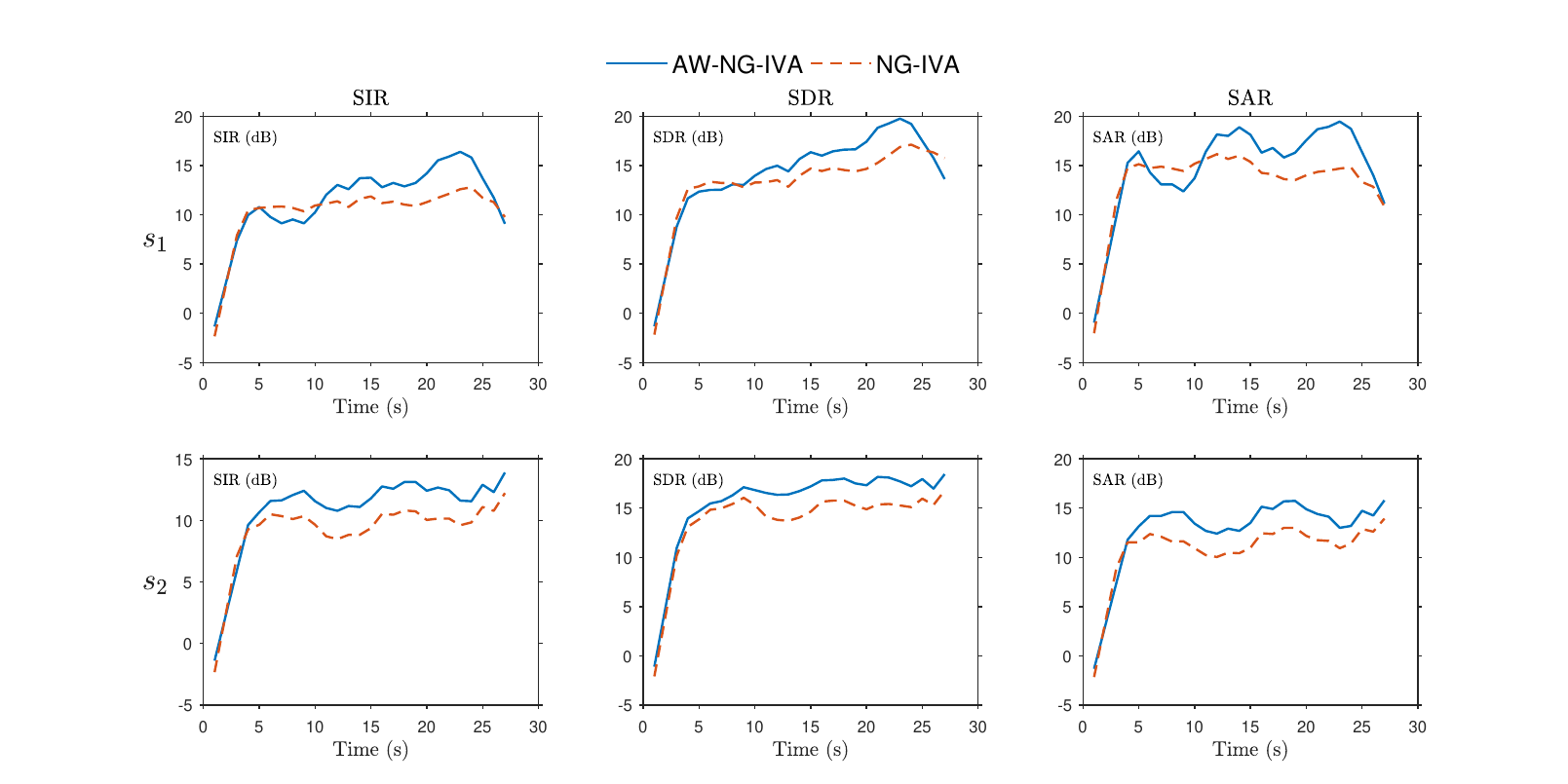}
\caption{Instantaneous separation performance for the 1F+1M simulated mixture. Rows correspond to the two source estimates and columns to SIR, SDR, and SAR. Each panel compares AW-NG-IVA with the determined-channel NG-IVA baseline on the same evaluation grid.}
\label{fig:instantaneous_two}
\end{figure*}

\begin{figure*}[!t]
\centering
\includegraphics[width=1.05\textwidth]{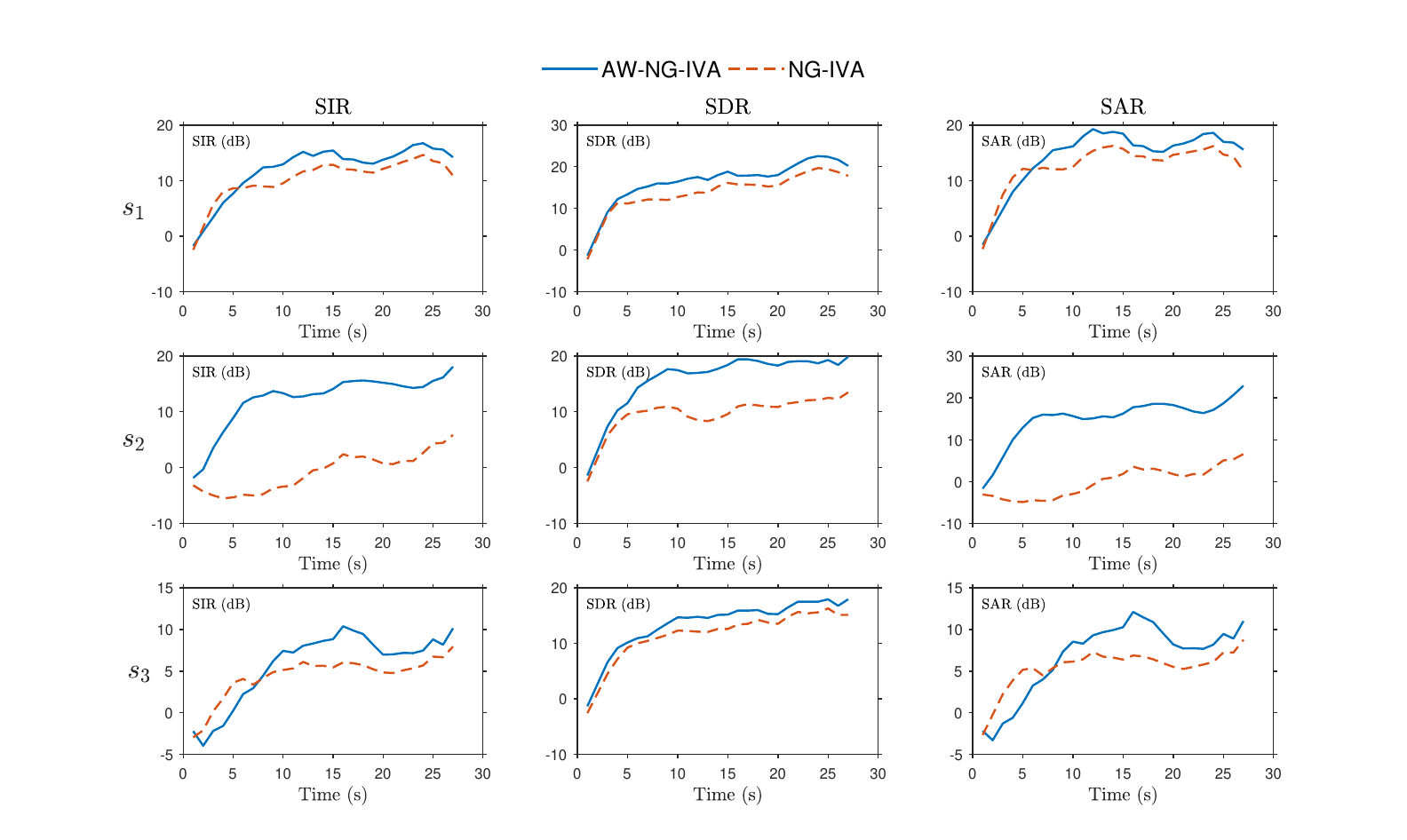}
\caption{Instantaneous separation performance for the 2F+1M simulated mixture. Rows correspond to the three source estimates and columns to SIR, SDR, and SAR. Each panel compares AW-NG-IVA with the determined-channel NG-IVA baseline on the same evaluation grid.}
\label{fig:instantaneous_three}
\end{figure*}

Table~\ref{tab:simulation_results} summarizes the converged performance, while Figs.~\ref{fig:instantaneous_two} and~\ref{fig:instantaneous_three} illustrate the evolution of SIR, SDR, and SAR throughout the adaptation. For the 1F+1M mixture, both methods exhibit a rapid initial improvement, after which AW-NG-IVA generally maintains higher performance for the two sources. The converged averages confirm this trend: SIR increases from $10.83$ to $12.06$ dB, SDR from $16.06$ to $16.82$ dB, and SAR from $13.16$ to $15.14$ dB. The gain is particularly visible in SIR and SAR, indicating improved interference rejection and reduced separation artifacts.

The advantage becomes more pronounced for the 2F+1M mixture. Although the gains for source~1 are moderate, the instantaneous trajectories show a clear separation between the two methods for sources~2 and~3. In particular, NG-IVA fails to properly separate source~2, with its SIR remaining close to or below $0$ dB during a large part of the recording, whereas AW-NG-IVA rapidly reaches substantially higher values. Averaged over the three outputs, SIR, SDR, and SAR increase from $5.62$, $13.09$, and $7.02$ dB to $11.75$, $17.06$, and $13.94$ dB, respectively. Overall, the results indicate that exploiting the additional microphone information becomes increasingly beneficial as the separation problem becomes more challenging.
\begin{table}[t]
\centering
\caption{Average separation performance for the retained simulated configurations in dB.}
\label{tab:simulation_results}

\scriptsize
\setlength{\tabcolsep}{3.2pt}
\renewcommand{\arraystretch}{1.08}

\begin{tabular}{@{}llccccc@{}}
\toprule

\multirow{2}{*}{Metric}
&
\multirow{2}{*}{Method}
&
\multicolumn{2}{c}{1F+1M}
&
\multicolumn{3}{c}{2F+1M}
\\

\cmidrule(lr){3-4}
\cmidrule(lr){5-7}

&
&
$s_1$
&
$s_2$
&
$s_1$
&
$s_2$
&
$s_3$
\\

\midrule

\multirow{2}{*}{SDR}
&
AW-NG-IVA
&
\textbf{17.88}
&
\textbf{15.76}
&
\textbf{18.32}
&
\textbf{17.78}
&
\textbf{15.08}
\\

&
NG-IVA
&
{17.10}
&
{15.01}
&
15.39
&
10.68
&
13.19
\\

\midrule

\multirow{2}{*}{SAR}
&
AW-NG-IVA
&
\textbf{16.37}
&
\textbf{13.91}
&
\textbf{16.62}
&
\textbf{17.00}
&
\textbf{8.20}
\\

&
NG-IVA
&
14.65
&
11.67
&
14.33
&
0.56
&
6.16
\\

\midrule

\multirow{2}{*}{SIR}
&
AW-NG-IVA
&
\textbf{12.70}
&
\textbf{11.41}
&
\textbf{14.01}
&
\textbf{14.12}
&
\textbf{7.13}
\\

&
NG-IVA
&
11.80
&
9.86
&
11.74
&
$-0.21$
&
5.32
\\

\bottomrule
\end{tabular}
\end{table}

The converged averages do not fully describe the online behavior because they conceal the initial adaptation and the subsequent frame-to-frame fluctuations. The instantaneous SIR, SDR, and SAR trajectories are therefore retained for both configurations. Figure~\ref{fig:instantaneous_two} shows the 1F+1M case, whereas Fig.~\ref{fig:instantaneous_three} shows the more demanding 2F+1M case.


\subsection{Gradient convergence}

\begin{figure}[t]
\centering
\includegraphics[width=0.98\columnwidth]{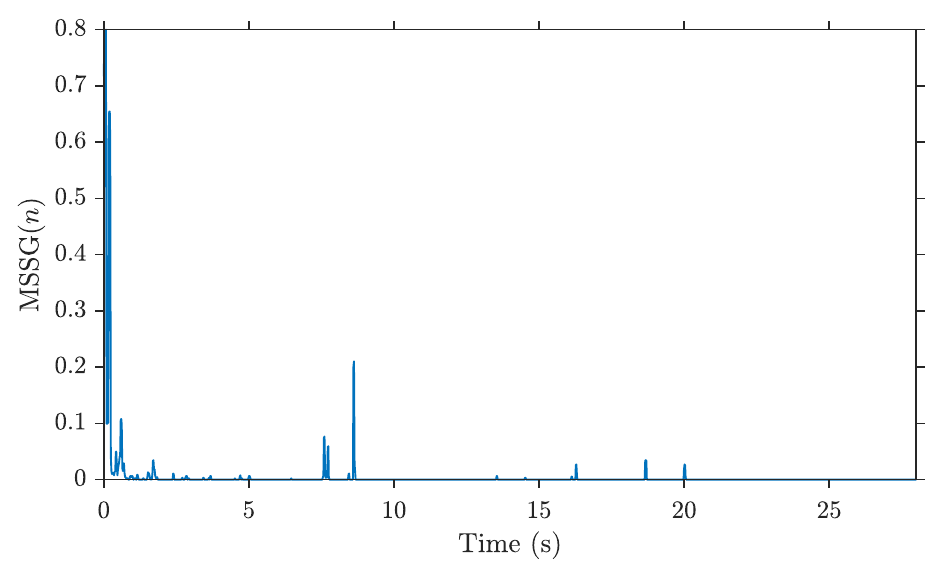}
\caption{Evolution of the mean squared sum of gradients (MSSG) over time. The strong initial transient is followed by substantially smaller stochastic updates.}
\label{fig:mssg}
\end{figure}

The MSSG trajectory in Fig.~\ref{fig:mssg} contains a dominant initial transient followed by values concentrated close to zero, with a small number of isolated later peaks. This behavior is consistent with the rapid initial adjustment of the demixing matrices followed by stochastic tracking around a locally stable solution. The occasional peaks indicate subsequent corrective updates rather than exact monotonic convergence, as expected from a one-frame stochastic natural-gradient implementation.

\subsection{Runtime}

For the real 1M+1F recording, informal listening indicated that distinguishable separation began after approximately $4$ s with adaptive whitening and after approximately $8.5$ s with the determined baseline. On the reported computer, processing the two-speaker recording required approximately $78$ s for the baseline and $150$ s for the adaptive-whitening version. Both exceed the $27$-s recording duration, so the implementation is framewise and online but not real-time. The approximately twofold runtime confirms that repeated covariance eigendecompositions are the principal bottleneck.

\section{Conclusion}
\label{sec:conclusion}

An adaptive-whitening front-end was combined with nonholonomic online NG-IVA for overdetermined blind speech separation. The method recursively tracks one-sample mean and covariance information, extracts a rank-$L$ whitened representation, and updates the IVA demixing matrices from a one-frame scored-correlation estimate. The formulation connects the Kullback--Leibler independence criterion to the multivariate Laplacian score and distinguishes the scored-correlation matrix $\scorecorr$ from the observation covariance $\mathbf R_{\vb{xx}}$.

\end{document}